\pdfoutput=1
\documentclass{article}

\usepackage{arxiv}
\usepackage[utf8]{inputenc}
\usepackage[T1]{fontenc}
\usepackage{amsmath}
\usepackage{amssymb}
\usepackage{graphicx}
\usepackage{booktabs}
\usepackage{natbib}
\usepackage{color}
\usepackage[colorlinks,citecolor=blue,urlcolor=red]{hyperref}

\newcommand{\red}{\color{black}}
\newcommand{\blue}{\color{black}}

\title{Group sequential methods for comparing average hazard in randomized clinical trials}

\author{
    Hajime~Uno\thanks{Email: huno@ds.dfci.harvard.edu} \\
    Department of Data Science\\
    Dana-Farber Cancer Institute\\
    Boston, MA, USA \\
    \And
    Lu~Tian\\
    Department of Biomedical Data Science\\
    Stanford University\\
    Stanford, CA, USA \\
}

\date{}

\renewcommand{\headeright}{Preprint, not peer reviewed}
\renewcommand{\undertitle}{Preprint. This version has not been peer reviewed.}
\renewcommand{\shorttitle}{Group sequential methods for AH}

\hypersetup{
pdftitle={Group sequential methods for comparing average hazard in randomized clinical trials},
pdfauthor={Hajime Uno, Lu Tian},
}

\begin{document}

\maketitle

\baselineskip=15pt

\begin{abstract}
This paper develops group sequential testing procedures for comparing two treatment groups using the average hazard (AH), a recently proposed model-free summary of the event-time distribution. Unlike the hazard function, the AH represents the expected number of events per unit person-time over a prespecified time window and supports both absolute and relative treatment contrasts without restrictive modeling assumptions. We derive the joint distribution of AH-based test statistics across interim and final analyses, and rejection boundaries can be obtained using a Monte Carlo procedure based on the estimated covariance structure. When a common truncation time is used, the test statistics satisfy the independent-increments property, allowing standard group sequential design software to be used. Simulation studies demonstrate good finite-sample performance of the proposed methods. A working example based on a simulated trial mimicking the CheckMate~057 study in advanced non-small-cell lung cancer illustrates the practical implementation of the testing procedure.

\end{abstract}


\section{Introduction}

The hazard ratio (HR), defined through Cox's proportional hazards
(PH) model, has long served as the dominant summary measure for
quantifying treatment effects on time-to-event outcomes. When the PH
assumption is violated, however, the HR becomes difficult to interpret
and is heavily influenced by accrual timing, censoring patterns, and
duration of follow-up \citep{Uno:2014ii,Horiguchi2019-xc}, particularly in modern
settings such as immunotherapy trials, where treatment effects may
emerge late or vary over time. Increasing attention has therefore
turned toward alternative estimands that summarize differences in
survival distributions without strong modeling assumptions, including
restricted mean survival time (RMST) \citep{Royston:2013ho,Uno:2014ii}, median
survival, milestone survival probabilities, and average hazard (AH)
\citep{Uno2023-sm}. Between-group contrasts
based on these quantities admit both absolute and relative
interpretations and are consistent with reporting guidelines that
emphasize reporting both effect-size scales \citep{Hopewell2025-we,
annals}.

Among these alternatives, the AH \citep{Uno2023-sm,Uno2024-lg,Qian2025-bd,Xiong2025-bi,Horiguchi2025-yl,Horiguchi2026}
---also called a generalized hazard in some recent
literature \citep{Snapinn2022-wf,Jackson2025-vq}---is a model-free
summary of the event time distribution defined as
\begin{equation}
AH(\tau) = \frac{E\{I(T \le \tau)\}}{E(T \wedge \tau)}
        = \frac{1 - S(\tau)}{\int_0^\tau S(u)\, du},
\label{eq:AH}
\end{equation}
where $I(A)$ is the indicator function for event $A$, $S(\cdot)$ is the survival function of the event time $T$ and $\tau > 0$ is a prespecified truncation time. 
The AH is a population measure that can be interpreted as the incidence rate per person-time averaged over $[0,\tau].$ 
It is independent of the censoring distribution, 
in contrast to the conventional sample person-time incidence rate \cite{rothman2008modern}, whose limit converges to a quantity that depends on the underlying censoring time distribution unless $T$ is exponential. 
Nonparametric inference for the ratio and difference of AH (RAH and DAH) between two groups has been developed \citep{Uno2023-sm,Qian2025-bd}, and regression analysis for AH has also been developed \citep{Uno2024-lg}. 
More recently, a long-term AH that assesses delayed treatment effects over a late time window has been proposed \citep{Horiguchi2025-yl}. Practical guidance for using AH as the primary analysis of randomized clinical trials (RCTs), including sample-size determination and tools for timing the analysis, has also been provided \citep{Horiguchi2026}. 
These methods are implemented in the \texttt{survAH} \textsf{R} package \citep{uno2025survah} and the \texttt{stah} command in \textsf{Stata} \citep{xing2025stah}, with design and analysis tools in the companion \texttt{survAHtools} \textsf{R} package \citep{horiguchi2026survahtools}.

It is important to distinguish RAH from the so-called \textit{average
hazard ratio} (AHR) \citep{Kalbfleisch1981-xo,Schemper:1992tt,
Xu:2000kja,Schemper:2009uk,Cortes-Martinez2021-ac}, despite the
similar terminology. AHR is a weighted average of the time-specific
hazard ratios and does not yield group-specific absolute
hazard summaries. In contrast, the framework of the AH-based analysis first estimates $AH(\tau)$ separately within each group as a population summary, and
then forms a contrast such as RAH or DAH. The two approaches differ in
estimands, estimation strategies, and inferential goals.

Despite these advances, to the best of our knowledge, the AH-based interim monitoring has not been worked out yet, while the methods for RMST-based interim monitoring have been developed \citep{Murray:1999uc,lu2020-qv}.  
In this paper, we (i) derive the joint asymptotic distribution of the log-RAH test statistics from multiple interim analyses and final analysis, including the cross-covariance matrix governing their dependence; (ii) demonstrate the canonical
independent-increments form under a fixed $\tau$ across analyses, which connects the conventional alpha-spending function approach \citep{LanDeMets1983,KimDeMets1987} and standard packages calculating the critical value for each analysis, 
and (iii) develop a Monte Carlo procedure to handle analysis-dependent truncation time
$\tau_\ell$, a regime particularly natural for AH-based interim monitoring. In addition to the log-RAH, the DAH analogue is also given in Appendix~A.
Section~\ref{sec:method} develops the methodology;
Section~\ref{sec:simulation} reports numerical studies covering three alternative scenarios and a null; Section~\ref{sec:example} illustrates the procedure
on a simulated immunotherapy trial; and Section~\ref{sec:remarks}
discusses implications and limitations.

\section{Group Sequential Methods for Average Hazard Comparisons}
\label{sec:method}

\subsection{Notations}
\label{ssec:notations}
We use the same notations as were used by \cite{Murray:1999uc}.
We assume that the total planned sample size is $n.$ 
Let $\left\{ E_{i}\right\}_{i=1,\ldots,n}$ denote the entry times for $n$ study subjects. These are measured calendar time from the study activation. Since RCTs have a bounded accrual period and patients are enrolled independently at different time points randomly, we assume $\left\{ E_{i} \right\}$ are bounded, positive random variables and independent of each other. 
Let $T_{i}$ and $V_{i}$ be the event time and censoring time, respectively, for subject $i,$  measured from $E_i$, the study entry time of the subject. 
We assume that, within each group, the entry time $E_{i},$ the event time $T_{i},$ and the censoring time $V_{i}$ are independent.
Let $t$ denote the calendar time for conducting an analysis.
If $T_{i}>t-E_{i}>0,$ the event has not been observed at the time of analysis.  
So, we denote the observed time at analysis time $t$ as 
$X_{i}(t)  =  T_{i}\wedge V_{i} \wedge (t-E_{i}),$ and the event indicator is  
$\Delta_{i}(t)  =  I(T_{i} \le (t-E_{i}) \wedge V_{i}),$ which takes 1 if the event time has been observed by $t,$ and 0 otherwise.  For treatment arm $g$ (defined below), let
$H_g(t,x) = \Pr(x \le (t-E_i)\vee  V_i  \mid i \in g) / \Pr(E_i \le t \mid i \in g)$
denote the conditional probability that a subject at arm-$g$ enrolled
prior to $t$ is not censored at patient time $x$, combining
random censoring ($V_i$) with administrative follow-up ($t - E_i$).

\subsection{Group Sequential Test Statistics}
Let \( g \in \{0, 1\} \) index the treatment groups, with \( g=0 \) for control and \( g=1 \) for treatment.
We assume that $\pi_{g} = n_{g}/n > 0 $
for $g=0,1,$ where $ n = n_0 + n_1$ is the planned (final) total sample size.
Suppose a total of \( L \) analyses are conducted, indexed by \( \ell = 1, \ldots, L \), with \( \ell=1 \) to \( L-1 \) denoting interim analyses and \( \ell=L \) the final analysis. Let \( t_\ell \) denote the calendar time for the \( \ell \)th analysis, and let \( \tau_\ell \) denote the truncation time used for AH at analysis \( \ell \).  The sample sizes at calendar time $t_\ell$ are $n_g(t_\ell) = \sum_{i\in g} I(E_i \le t_\ell)$ and
$n(t_\ell) = n_0(t_\ell) + n_1(t_\ell)$; under randomization,
$n_g(t_\ell)/n(t_\ell) \to \pi_g$ as $n\to\infty$ for any fixed
$t_\ell.$ 
At the \( \ell \)th analysis, the AH in group $g$ is denoted by
$ \eta_g(\tau_\ell) = F_g(\tau_\ell)/R_g(\tau_\ell)$,
where \( F_g(\cdot) = 1 - S_g(\cdot) \) is the cumulative incidence
probability of the event time $T$ in group $g$ and
\( R_g(t) = \int_0^t S_g(u)\,du \) is the RMST. The RAH estimand for
the between-group comparison is
$$\theta_{R}(\tau_\ell) = \frac{\eta_1(\tau_\ell)}{\eta_0(\tau_\ell)}
= \frac{1-S_1(\tau_\ell)}{\int_0^{\tau_\ell} S_1(u)\,du}\bigg/
  \frac{1-S_0(\tau_\ell)}{\int_0^{\tau_\ell} S_0(u)\,du}.$$
With Kaplan--Meier plug-ins $\hat{S}_g(t_\ell,\cdot)$ formed from the
data available at calendar time $t_\ell$, the corresponding test
statistic is
$$\{\mathcal{T}_R(t_\ell,\tau_\ell)\}_{\ell=1}^{L}
   = \{n(t_\ell)^{1/2}\log\hat\theta_R(t_\ell,\tau_\ell)\}_{\ell=1}^{L},$$
where $\hat\theta_R(t_\ell,\tau_\ell)$ is the same ratio with $S_g$
replaced by $\hat S_g(t_\ell,\cdot).$
The null hypothesis is $H_0^R:\theta_R(\tau_\ell)=1$ (equivalently
$\log\theta_R(\tau_\ell)=0$) for all $\ell$.

\subsection{Asymptotic Distribution and its Covariance}
\label{ssec:covariance}

We assume the within-group independence of $(E_i,T_i,V_i)$ from
Section~\ref{ssec:notations} and the following regularity conditions:
$L$ is fixed; $0<\tau_\ell\le\tau_{\max}<\infty$ with $F_g(\tau_{\max})>0$ and $R_g(\tau_{\max})>0$; $H_g(t_\ell,u)\,S_g(u)$ is bounded
away from $0$ on $u\in[0,\tau_\ell]$; and
$n_g(t_\ell)/n(t_\ell)\to\pi_g\in(0,1)$ as $n\to\infty$.
Under these conditions, by \citet{Uno2023-sm},
$$Q_{R}(t_{\ell},\tau_{\ell})=\sqrt{n(t_{\ell})}\{\log\hat{\theta}_{R}(t_{\ell},\tau_{\ell})-\log\theta_{R}(\tau_{\ell})\}$$
converges in distribution to a zero-mean Gaussian with variance
$$\operatorname{Var}\{Q_{R}(t_{\ell},\tau_{\ell})\}
 = \pi_{1}^{-1}V_{1}(t_{\ell},\tau_{\ell})+\pi_{0}^{-1}V_{0}(t_{\ell},\tau_{\ell}),$$
where
\begin{equation}
V_{g}(t_{\ell},\tau_{\ell})=\int_{0}^{\tau_{\ell}}\left\{ \frac{1}{F_{g}(\tau_{\ell})}-\frac{R_{g}(u)}{R_{g}(\tau_{\ell})}\right\} ^{2}\frac{d\Lambda_{g}(u)}{H_{g}(t_{\ell},u)\,S_{g}(u)},
\label{eq:Vg}
\end{equation}
with $\Lambda_{g}(\cdot)$ being the cumulative hazard. It then follows that under
$H_{0}^{R}$ the joint distribution of $\{{\cal T}_{R}(t_{\ell},\tau_{\ell})\}_{\ell=1}^{L}$
is asymptotically multivariate Gaussian distribution with mean zero.
To characterize the covariance of this distribution, consider two
calendar time points $t_{1}<t_{2}$. Since groups 0 and 1 are independent,
we focus on the contribution from group $g.$ 
Let \[
{\cal R}_{g}(t,\tau)={n_{g}(t)}^{\frac{1}{2}}\left\{
   \log\hat{\eta}_{g}(t,\tau)-\log\eta_{g}(\tau)\right\}.
\]
A Taylor expansion of
$\log\hat{\eta}_{g}(t,\tau)$ in
$(\hat{\Lambda}_{g},\,\hat{R}_{g})$ around $(\Lambda_{g},R_{g})$
yields the asymptotic approximation
\begin{equation}
\operatorname{Cov}\left\{ {\cal R}_{g}(t_1,\tau_1), {\cal R}_{g}(t_2,\tau_2)\right \}
=\left(\frac{n_{g}(t_{1})}{n_{g}(t_{2})}\right)^{1/2}{\cal Q}_{g}(t_{1},t_{2},\tau_{1},\tau_{2})+o_{p}(1),
\label{eq:cov-Rg}
\end{equation}
where ${\cal Q}_{g}$ is given by
\begin{align}
{\cal Q}_{g}(t_{1},t_{2},\tau_{1},\tau_{2})= & \left(\frac{S_{g}(\tau_{1})}{F_{g}(\tau_{1})}\cdot\frac{S_{g}(\tau_{2})}{F_{g}(\tau_{2})}\right)\int_{0}^{\tau_{1}\wedge\tau_{2}}\frac{d\Lambda_{g}(u)}{H_{g}(t_{2},u)S_{g}(u)} \nonumber \\
 & +\frac{1}{R_{g}(\tau_{1})R_{g}(\tau_{2})}\int_{0}^{\tau_{1}\wedge\tau_{2}}\left\{ R_{g}(\tau_{1})-R_{g}(u)\right\} \left\{ R_{g}(\tau_{2})-R_{g}(u)\right\} \frac{d\Lambda_{g}(u)}{H_{g}(t_{2},u)S_{g}(u)} \nonumber \\
 & +\frac{S_{g}(\tau_{1})}{F_{g}(\tau_{1})R_{g}(\tau_{2})}\int_{0}^{\tau_{1}\wedge\tau_{2}}\left\{ R_{g}(\tau_{2})-R_{g}(u)\right\} \frac{d\Lambda_{g}(u)}{H_{g}(t_{2},u)S_{g}(u)} \nonumber \\
 & +\frac{S_{g}(\tau_{2})}{F_{g}(\tau_{2})R_{g}(\tau_{1})}\int_{0}^{\tau_{1}\wedge\tau_{2}}\left\{ R_{g}(\tau_{1})-R_{g}(u)\right\} \frac{d\Lambda_{g}(u)}{H_{g}(t_{2},u)S_{g}(u)}.
\label{eq:Qg-kernel}
\end{align}
Therefore,
\begin{equation}
\operatorname{Cov}\left[{\cal T}_{R}(t_{1},\tau_{1}),{\cal T}_{R}(t_{2},\tau_{2})\right]=\sum_{g=0}^{1}\left(\frac{n_{g}(t_{1})}{n_{g}(t_{2})}\right)^{1/2} \frac{{\cal Q}_{g}(t_{1},t_{2},\tau_{1},\tau_{2})}{\pi_{g}}.
\label{eq:cov-TR}
\end{equation}

In practice, the unknown quantities in ${\cal Q}_{g}$ can be replaced
by their empirical counterparts computed from
the data available at each analysis: the proportion $\pi_{g}$ is replaced by $n_{g}(t_{\ell})/n(t_{\ell}),$ $S_{g}(u)$ by the Kaplan--Meier estimator $\hat{S}_{g}(t_{\ell},u)$, $\Lambda_{g}(u)$ by the Nelson--Aalen estimator $\hat{\Lambda}_{g}(t_{\ell},u)$ or $-\log\hat{S}_{g}(t_{\ell},u)$, $R_{g}(\tau)$ by $\hat{R}_{g}(\tau)=\int_{0}^{\tau} \hat{S}_{g}(u)du$, 
and the product $H_{g}(t_{\ell},u)\,S_{g}(u)$ in the integrand by the empirical at-risk fraction 
$$\frac{Y_{g}(t_{\ell},u)}{n_{g}(t_{\ell})}=\frac{1}{n_{g}(t_{\ell})}\sum_{i\in g} I(E_{i}\le t_{\ell},\,X_{i}(t_{\ell})>u),$$
where, with a slight abuse of notation, $g$ also represents the index set of the group $g.$ An important point is that ${\cal Q}_g$ can be estimated only using data observed in these two analyses.

The analogous DAH-based estimand $\theta_D(\tau_\ell) = \eta_1(\tau_\ell) - \eta_0(\tau_\ell)$ and the asymptotic distribution of the sequence of the test statistics $\mathcal{T}_D(t_\ell,\tau_\ell)= n(t_\ell)^{1/2}\hat\theta_D(t_\ell,\tau_\ell)$ for $\ell = 1, \ldots, L$ are developed in Appendix~A.

\subsection{Independent Increment Structure with a Fixed $\tau$}
\label{ssec:indep-increments}
When the same truncation time $\tau_{1}=\tau_{2}=\tau$ is used in two analyses, the kernel
${\cal Q}_{g}(t_{1},t_{2},\tau,\tau)$ collapses to
$\operatorname{Var}\{{\cal R}_{g}(t_{2},\tau)\}$ (Appendix~B) and
the covariance identity of Section~\ref{ssec:covariance} simplifies,
for $t_{1}\le t_{2}$ to
$\operatorname{Cov}\{{\cal T}_{R}(t_{1},\tau),{\cal T}_{R}(t_{2},\tau)\}
= \{n(t_{1})/n(t_{2})\}^{1/2}\,\sigma_{R}^{2}(t_{2},\tau),$
where $\sigma_{R}^{2}(t,\tau)=\operatorname{Var}\{{\cal T}_{R}(t,\tau)\}$.
This is equivalent to the canonical
independent-increments form of \citet{Murray:1999uc} on the
cumulative-information scale $I(t)=n(t)/\sigma_{R}^{2}(t,\tau)$
(Appendix~B); the standardized sequence
$Z_{\ell} = {\cal T}_{R}(t_{\ell},\tau)/\sigma_{R}(t_{\ell},\tau)$
satisfies
$\operatorname{Corr}(Z_{\ell}, Z_{m}) = \{I(t_{\ell})/I(t_{m})\}^{1/2}$
($\ell\le m$). The implications of this structure for sequential
boundary computation are developed in Section~\ref{ssec:boundaries}.

Note that the cross-covariance does not reduce to a function of the per-analysis variances alone, when the truncation times vary across analyses.

\subsection{Derivation of Sequential Boundaries}
\label{ssec:boundaries}

Let $\{\alpha_{\ell}\}_{\ell=1}^{L}$ denote a user-specified sequence
of non-negative increments satisfying
$\sum_{\ell=1}^{L} \alpha_{\ell} = \alpha$, where $\alpha_{\ell}$ is
the portion of the overall type~I error rate $\alpha$ allocated to
the $\ell$th analysis. The increments $\{\alpha_\ell\}$ may be
fixed in advance (e.g., $\alpha_\ell=0.05/3$ or $(0.01,0.01,0.03)$
for $L=3$) or determined via a pre-specified error-spending function $\alpha^{*}(\cdot)$ and a pre-specified information time definition; 
both specifications are supported by the procedure below.

We now derive the log-RAH test statistic
${\cal T}_{R}(t_{\ell},\tau_{\ell})$; 
Let $\sigma_{R}(\ell,m) = \operatorname{Cov}\{{\cal T}_{R}(t_{\ell},\tau_{\ell}),
{\cal T}_{R}(t_{m},\tau_{m})\}$ as in Section~\ref{ssec:covariance},
$Z_{\ell} = {\cal T}_{R}(t_{\ell},\tau_{\ell})/\sqrt{\sigma_{R}(\ell,\ell)}$,
and the $L$ by $L$ correlation matrix $\Sigma=\{\rho_{\ell m}\}$ with
$\rho_{\ell m} = \sigma_{R}(\ell,m)/\sqrt{\sigma_{R}(\ell,\ell)\,\sigma_{R}(m,m)}$.
Under $H_{0}$, $(Z_{1},\ldots,Z_{L})^{\top}$ is asymptotically
$\mathcal{N}_L(\mathbf{0},\Sigma)$. The two-sided rejection boundaries
$c_{1},\ldots,c_{L}$ are defined by the sequential unconditional
constraints
\begin{equation}
P\!\left(|Z_{\ell}| \ge c_{\ell},\ |Z_{j}|<c_{j}\ \forall\, j<\ell\right)
= \alpha_{\ell}, \qquad \ell=1,\ldots,L,
\label{eq:bdy-constraint}
\end{equation}
so the cumulative type~I error through analysis $\ell$ equals
$\sum_{j\le\ell}\alpha_{j}$ and the total equals $\alpha$. A
one-sided version replaces $|Z_\ell|$ with $-Z_\ell$ when treatment
benefit corresponds to lower AH (i.e., to negative $Z$ for
$\log\hat\theta_R$), or with $+Z_\ell$ when it corresponds to
higher AH; rejection then occurs at the favorable extreme only.

With a constant truncation time $\tau_\ell=\tau, \ell=1, \cdots, L$, the independent-increments structure of test statistics described in Section~\ref{ssec:indep-increments} makes \eqref{eq:bdy-constraint} tractable by recursive integration, which is what off-the-shelf group-sequential design software (e.g., the \textsf{R} packages \texttt{ldbounds} and \texttt{gsDesign}) implements directly. Under varying $\tau_\ell$ the sequence is not Markov and those tools no longer apply; a Monte Carlo procedure is a simple practical solution.

{\blue
Assume that the null has not been rejected in the previous analyses, at $t_\ell$, i.e., in the $\ell$th analysis, $\Sigma_\ell$, the covariance matrix of $(Z_1, \cdots, Z_\ell)'$, is replaced by a plug-in estimate $\widehat\Sigma_\ell$ based on data observed up to calendar time $t_\ell$. The Monte Carlo procedure draws $K$ independent samples $\{(Z_{1}^{(k)},\ldots,Z_{\ell}^{(k)})'\}_{k=1}^{K}$ from $N(\mathbf{0},\widehat{\Sigma}_\ell)$ and let  $c_{\ell}$ be 
{\red $$\mbox{the~} 100\left( 1- \frac{\alpha_{\ell}} {1-\sum_{j<\ell}\alpha_j}\right)~\mbox{th percentile of}~ \{|Z_{\ell}^{(k)}|\,\mid |Z_{j}^{(k)}|<c_{j}\ \forall\,j<\ell\}_{k=1}^{K},$$}
so that \eqref{eq:bdy-constraint} is approximately satisfied. Consequently, the null hypothesis would be rejected at analysis $\ell$, if $|Z_{\ell}|\ge c_{\ell}$. 
Because the relevant variance-covariance matrix is consistently re-estimated at every analysis, the boundaries adapt to the observed information accumulation; under regularity conditions, the overall type~I error converges to $\alpha$ as $n\to\infty$ and $K \to \infty$ (Appendix~C). 
In practice, a large number of Monte Carlo samples (e.g., $K=10^6$) is recommended to obtain stable rejection boundaries.

The same procedure can be used to derive the rejection boundaries for a group-sequential test based on the difference in AH. The only modification is to replace $\hat{\Sigma}_\ell$ with the corresponding estimator of the variance--covariance matrix of the DAH estimators in Appendix~A.
}

\section{Numerical Studies}
\label{sec:simulation}

We evaluate the proposed group sequential procedures numerically.
Section~\ref{ssec:sim-config} describes the simulation configurations
and Section~\ref{ssec:sim-results} reports the empirical type~I error
rates and power, comparing the AH-based and RMST-based procedures
against log-rank benchmarks. Section~\ref{sec:example}
then walks through a single simulated trial in detail to illustrate
how the procedure unfolds in practice.

\subsection{Configurations}
\label{ssec:sim-config}

We examined four scenarios that represent qualitatively different patterns of between-group differences likely to be encountered in practice.

\begin{figure}[ht]
\centering
\includegraphics[width=\textwidth]{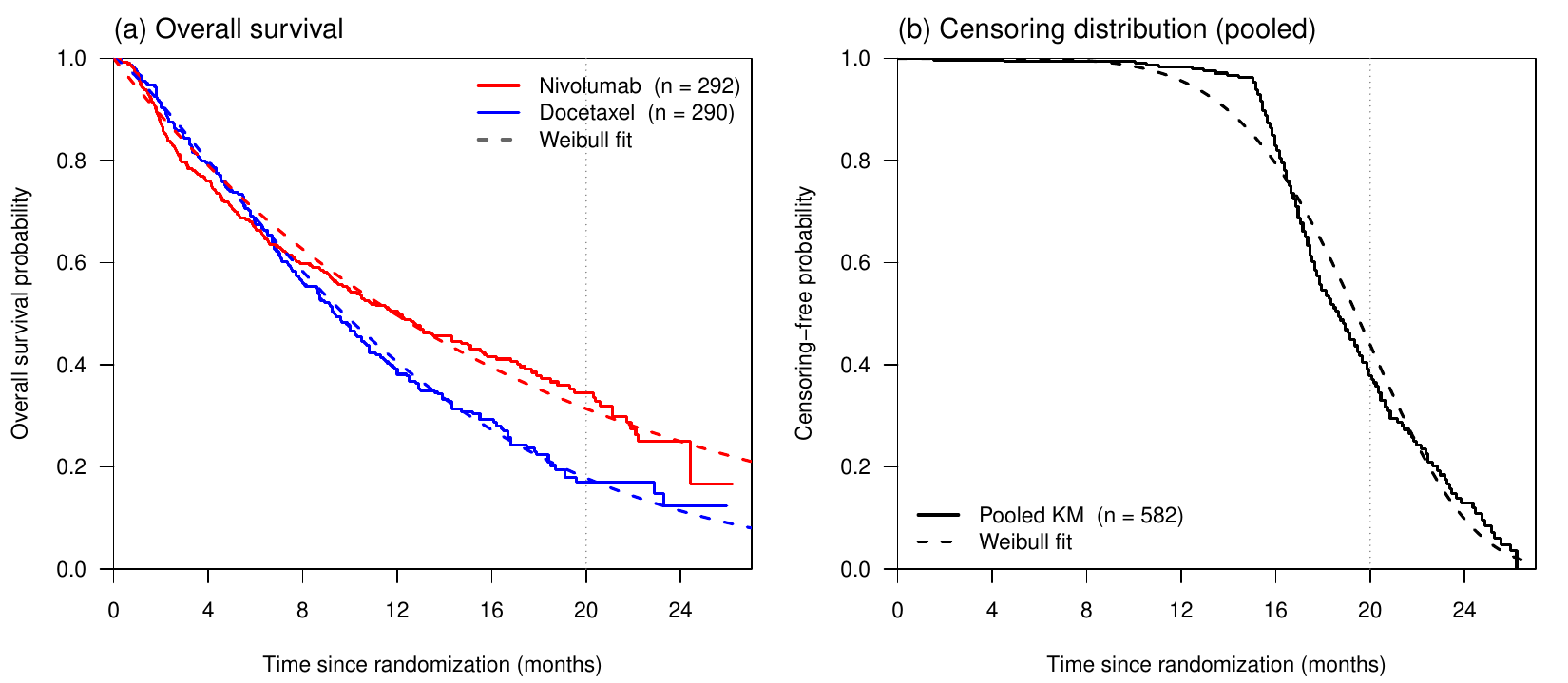}
\caption{CheckMate~057 overall survival data used to calibrate the numerical studies ($n=582$; 292 nivolumab, 290 docetaxel).
(a) Kaplan--Meier estimates of overall survival by treatment arm, with Weibull fits overlaid (dashed).
The vertical dotted line at $\tau = 20$ months marks the truncation time used in the fixed-$\tau$ design (the varying-$\tau$ design uses $\tau \in \{10, 15, 20\}$).
(b) Kaplan--Meier estimate of the censoring distribution (pooled across arms), with Weibull fit overlaid (dashed).
The fitted Weibull parameters used for the event-time overlays are shape~$= 0.989$, scale~$= 17.24$ for nivolumab and shape~$= 1.267$, scale~$= 13.02$ for docetaxel.}
\label{fig:km-cm057}
\end{figure}

\textbf{Scenario~A (delayed separation).}
Event times in each treatment group were generated independently from Weibull distributions, with shape and scale parameters estimated by maximum likelihood from the overall survival data of the CheckMate~057 trial \citep{Borghaei2015}, a phase III randomized study of nivolumab versus docetaxel in previously treated advanced non-squamous non-small-cell lung cancer ($n = 582$; 292 nivolumab and 290 docetaxel patients). Individual-level data from the CheckMate~057 trial were reconstructed from the published Kaplan--Meier curves and contained 419 observed deaths (193 nivolumab and 226 docetaxel) over a maximum follow-up of 26.2 months. Figure~\ref{fig:km-cm057} shows the Kaplan--Meier estimates together with the fitted Weibull survival curves used as the parametric data-generating model. For the treatment group (nivolumab), the shape and scale parameters were 0.989 and 17.24, respectively. For the control group (docetaxel), the corresponding parameters were 1.267 and 13.02. This pattern is typical of immunotherapy studies, where the two survival curves are similar early in follow-up and separate at later times.

\textbf{Scenario~B (proportional hazards).}
Both treatment arms use the shape parameter of the control group in Scenario~A (1.267). In addition, the treatment arm has its scale parameter increased to 16.34, yielding a constant hazard ratio of 0.75, corresponding to a 25\% reduction in hazard. This scenario serves as a reference setting in which the log-rank test is known to be asymptotically optimal.

\textbf{Scenario~C (crossing hazards).}
The treatment arm follows a Weibull distribution with shape parameter 1.7 and scale parameter 15, whereas the control arm retains the same Weibull distribution used in Scenario~A (shape parameter 1.267 and scale parameter 13.02). The two hazard functions cross at approximately $t = 15.0$ months: the treatment arm has a lower hazard early in follow-up but a higher hazard later, such that an early survival benefit is partially offset by a late survival disadvantage.

\textbf{Scenario~D (null hypothesis).}
Both treatment arms share the Weibull distribution of the control arm in Scenario~A (shape parameter 1.267 and scale parameter 13.02), i.e., $ S_1(t) = S_0(t), \qquad \forall t.$
Consequently, the global null hypothesis $\theta_R(\tau_\ell)=1$ holds for every truncation time. This scenario is used to assess the empirical type I error rate.

In all four scenarios, the randomization ratio was 1:1, accrual was uniform over an 11.1-month period, and the study end time was set at calendar month 26.2. Consequently, administrative censoring was induced by the combination of the accrual schedule and the study end date. The assumed cumulative accrual (uniform enrollment over the 11.1-month window) and subsequent follow-up pattern is graphically illustrated in Appendix~D. Additional random censoring times were generated from a Weibull distribution with shape parameter 1.878 and scale parameter 88.56, selected to mimic the censoring pattern observed in CheckMate~057. Specifically, these parameters were obtained by fitting a Weibull distribution to the censoring distribution during the first 15 months of follow-up in CheckMate~057, thereby isolating random censoring from administrative censoring, which didn't occur yet.

We considered two sample sizes: the original accrual rate in CheckMate~057, yielding $n = 582$ (accrual rate of 52.4 patients per month), and a reduced accrual rate, yielding $n = 200$ (accrual rate of 18.0 patients per month). Each simulated trial was analyzed using up to $L = 3$ analyses (two interim analyses and one final analysis) conducted at calendar times $t = 23$, $24$, and $25$ months under the fixed-$\tau$ design, or at $t = 15$, $20$, and $25$ months under the varying-$\tau$ design. The truncation times $\tau_\ell$ were set to be $\tau_\ell = 20$ months in the fixed-$\tau$ design, and to $(\tau_1, \tau_2, \tau_3) = (10, 15, 20)$ in the varying-$\tau$ design. We used fixed alpha-spending increments of $(0.01, 0.01, 0.03)$, which sum to a total type I error rate of $\alpha = 0.05$. All tests were two-sided, and $\log\hat{\theta}_R$ was used as the test statistic for the two-group comparison. The number of Monte Carlo replications used to compute the critical values was $K = 10^6$.
{\blue
For computational simplicity, the boundaries in each simulated trial were computed from a single covariance estimated from its complete data rather than re-estimated at each look (asymptotically equivalent to the procedure of Section~\ref{ssec:boundaries}).}
  
For benchmark procedures, we also implemented three alternative tests: 
\begin{enumerate}
\item an RMST-based sequential test, with rejection boundaries determined using the same Monte Carlo procedure, except that the estimated covariance matrix of the AH-based test statistics was replaced by that of the RMST-based test statistics \citep{Murray:1999uc, lu2020-qv}; 
\item  the standard log-rank group sequential test based on the conventional log-rank score statistic and the information-based correlation structure
\[
\sqrt{\frac{I(t_\ell)}{I(t_m)}}=\sqrt{\frac{d_\ell}{d_m}},
\]
where $d_\ell$ was the cumulative number of events observed through the analysis at time $t_\ell$; and 
\item the $\tau$-truncated log-rank test, which was identical to the standard log-rank group sequential test except that all follow-up times beyond $\tau_\ell$ are administratively censored at $\tau_\ell$ in analysis $\ell$.
\end{enumerate}
All four procedures reject the null hypothesis when $|Z_\ell| \ge c_\ell$. Each setting was replicated $5{,}000$ times.

\subsection{Simulation Results}
\label{ssec:sim-results}

Table~\ref{tab:sim-results} reports the empirical type~I error rates
under the global null (Scenario~D) and the empirical power under each of the
three alternative scenarios (Scenarios~A--C).  
The Monte Carlo standard error for the estimated type~I error or power in each
cell is approximately $\sqrt{0.05\times 0.95/5000}\approx 0.003$. 

\begin{table}[ht]
\centering
\caption{Empirical type~I error and power (nominal $\alpha = 0.05$,
two-sided) across the four design points ($n \times$ $\tau$-schedule).
Each cell is based on $5{,}000$ replications. Under Scenario~D
($H_0$) the data-generating Weibull is the CheckMate-057 control fit
(identical for both arms); Scenarios~A--C differ only in the
treatment-arm Weibull (Section~\ref{ssec:sim-config}). The AH and
RMST tests use the log-ratio statistic
$\log\{\eta_1(\tau_\ell)/\eta_0(\tau_\ell)\}$ and
$\log\{R_1(\tau_\ell)/R_0(\tau_\ell)\}$, respectively.}
\label{tab:sim-results}
\begin{tabular}{lcccc}
\hline
 & $n = 582$, & $n = 582$, & $n = 200$, & $n = 200$, \\
Method & fixed $\tau$ & varying $\tau$ & fixed $\tau$ & varying $\tau$ \\
\hline
\multicolumn{5}{l}{\textit{Type~I error, Scenario~D: null ($S_1 = S_0$)}} \\
AH                           & 0.051 & 0.052 & 0.053 & 0.054 \\
RMST                         & 0.053 & 0.052 & 0.049 & 0.049 \\
Log-rank (standard)          & 0.050 & 0.049 & 0.047 & 0.046 \\
Log-rank ($\tau$-truncated)  & 0.051 & 0.050 & 0.047 & 0.045 \\
\hline
\multicolumn{5}{l}{\textit{Power, Scenario A: delayed separation}} \\
AH                           & 0.857 & 0.836 & 0.422 & 0.400 \\
RMST                         & 0.573 & 0.567 & 0.242 & 0.238 \\
Log-rank (standard)          & 0.856 & 0.848 & 0.408 & 0.394 \\
Log-rank ($\tau$-truncated)  & 0.827 & 0.810 & 0.384 & 0.370 \\
\hline
\multicolumn{5}{l}{\textit{Power, Scenario B: proportional hazards}} \\
AH                           & 0.826 & 0.820 & 0.394 & 0.384 \\
RMST                         & 0.808 & 0.803 & 0.375 & 0.370 \\
Log-rank (standard)          & 0.846 & 0.842 & 0.404 & 0.396 \\
Log-rank ($\tau$-truncated)  & 0.835 & 0.830 & 0.397 & 0.385 \\
\hline
\multicolumn{5}{l}{\textit{Power, Scenario C: crossing hazards}} \\
AH                           & 0.503 & 0.710 & 0.219 & 0.290 \\
RMST                         & 0.871 & 0.931 & 0.429 & 0.491 \\
Log-rank (standard)          & 0.565 & 0.770 & 0.238 & 0.324 \\
Log-rank ($\tau$-truncated)  & 0.599 & 0.823 & 0.252 & 0.352 \\
\hline
\end{tabular}
\end{table}

All four procedures maintained the type~I error rate within $\pm 2$ Monte Carlo standard errors of the nominal level of $0.05$ across both sample sizes, with observed values ranging from $0.045$ to $0.054$ (Table~\ref{tab:sim-results}). The log-rank statistics were always well-defined. The AH and RMST statistics, which require sufficient follow-up to reach $\tau$, were undefined in $11/5{,}000 = 0.22\%$ of replicates under the fixed-$\tau$ design when $n=200$, and were always well-defined when $n=582$. Replicates with undefined statistics were treated as non-rejections; therefore, the reported type~I error rates are conservative.

Under \emph{Scenario~A} (delayed separation), the AH and standard log-rank tests were essentially tied for the highest power at $n=582$, with negligible differences between them, and both exceeded the RMST-based procedure by more than $25\%$. The power of the $\tau$-truncated log-rank test was approximately 2--3\% lower than that of the AH procedure. Because the standard log-rank test uses all observed events, whereas the $\tau$-truncated counterpart restricts attention to the same follow-up horizon as the AH procedure, the two log-rank test procedures bracket the information available for testing from above and below. The fact that the AH procedure achieved power comparable to that of the standard log-rank test despite using only information up to $\tau_\ell$ suggests a genuine efficiency advantage of the AH statistic rather than a difference in follow-up horizon. Under \emph{Scenario~B} (proportional hazards), the standard log-rank test was, as expected, the most powerful procedure, with the $\tau$-truncated log-rank test close behind. The AH- and RMST-based tests were roughly tied and trailed the standard log-rank test by approximately 2\%--4\% in power, representing a modest and well-known efficiency loss relative to the asymptotically optimal test. Under \emph{Scenario~C} (crossing hazards), the ordering reversed. The RMST-based test dominated the other procedures, with a substantial power advantage (for example, $87.1\%$ versus $50.3\%$ to compare with the AH-based test at $n=582$ under the fixed-$\tau$ design). This occurs because the early reduction in hazard accumulates into net gain in all subsequent survival probabilities that is more effectively captured by differences in RMST. In contrast, the AH summary places relatively less emphasis on reductions in hazard occurring early in follow-up. The qualitative ordering across the three scenarios broadly mirrors the  testing efficiency comparisons in non-sequential setting reported by \citet{Tian2018-hc} and \citet{Uno2023-sm}.  Finally, the expected calendar stopping times (Appendix~D) demonstrate that the procedure with the greatest power in a given scenario also tends to stop the trial earliest on average.

\section{A working example on a simulated trial based on CheckMate~057 study}
\label{sec:example}

\begin{figure}[ht]
\centering
\includegraphics[width=0.75\textwidth]{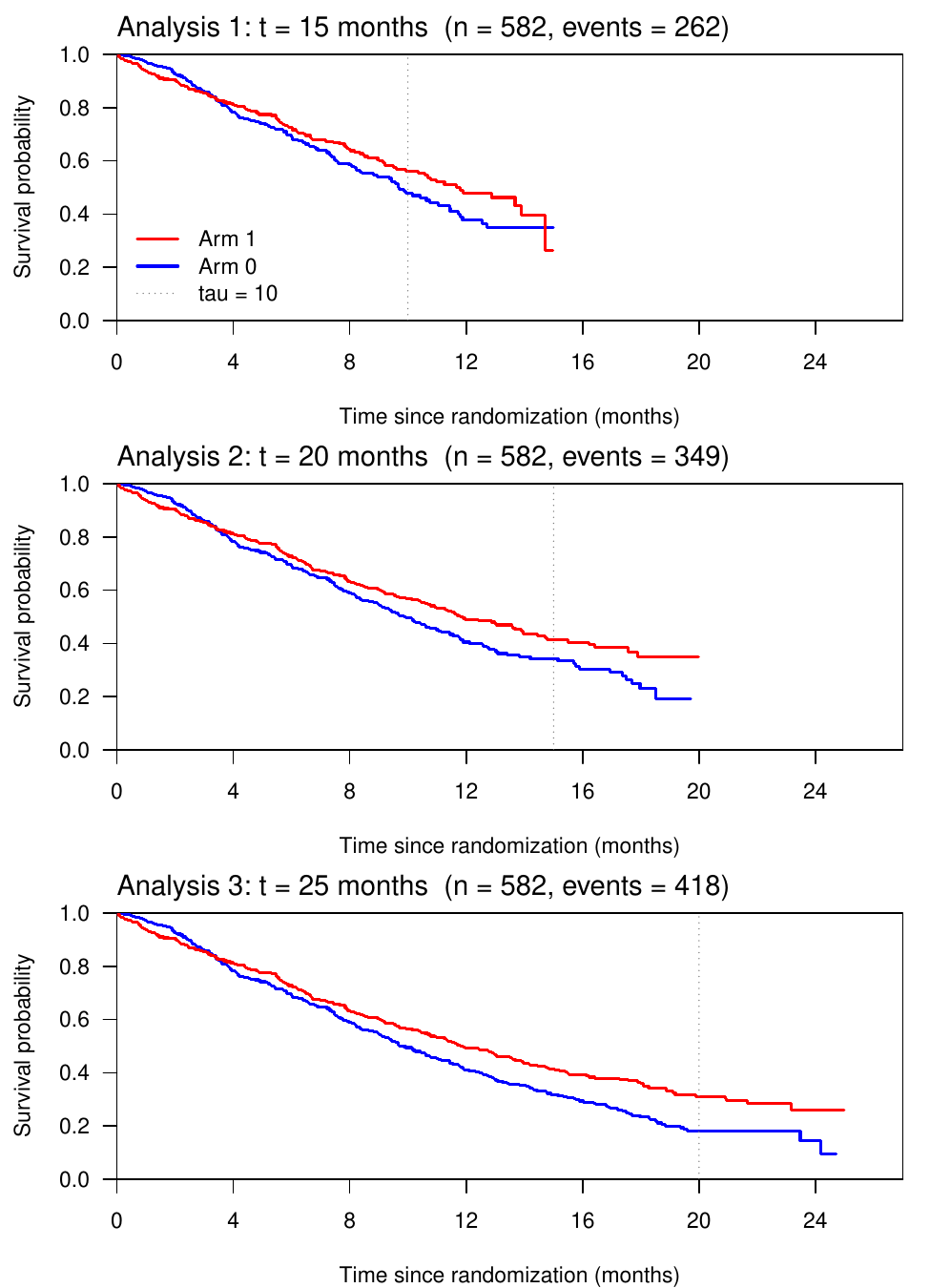}
\caption{Example trial: Kaplan--Meier estimates at
each of the three sequential analyses for the selected replicate.
The vertical dotted line in each panel marks $\tau_{\ell}$, which
increases from $10$ to $15$ to $20$ months across the three analyses.}
\label{fig:case-study-setting3-km}
\end{figure}

To illustrate how the proposed procedure operates in practice, we trace a synthetic randomized clinical trial whose data are simulated based on the CheckMate~057 study under Scenario~A (delayed separation) with $n=582$ patients. There are two planned interim analyses at month 15 and month 20, and one final analysis at month 25. We use different truncation times $\tau_{\ell}=10, 15,$ and $20$ at these three analyses. The type I error is allocated across the analyses as $1\%$, $1\%$, and $3\%$, respectively. With varying truncation times, the test-statistic sequence based on AH (and RMST) does not have the independent--increments property, and the rejection boundaries must therefore be obtained via Monte Carlo computation as described in Section~\ref{ssec:boundaries}. Table~\ref{tab:case-study-setting3} reports the per-analysis standardized test statistics $Z_{\ell}$, the rejection boundaries $c_{\ell}$, and the decisions for four procedures: the AH test (RAH with log transformation), the RMST test, and the two log-rank tests. Figure~\ref{fig:case-study-setting3-km} shows the Kaplan--Meier estimates based on the data available at each analysis. At the first two analyses, none of the four procedures rejects; in particular, at $t=15$ with $\tau=10$, only 262 events have been observed and the standardized statistics are modest. At the final analysis ($t=25$, $\tau=20$, 418 events), all four procedures reject the null hypothesis. A companion fixed-$\tau$ illustration is provided in Appendix~E.

\begin{table}[ht]
\centering
\caption{Example trial under Scenario~A with varying $\tau$:
per-analysis test statistics, rejection boundaries under the
fixed-increment spending $(0.01,0.01,0.03)$, and decisions.
The AH and RMST tests use the log-ratio statistic
$\log\{\eta_1(\tau_\ell)/\eta_0(\tau_\ell)\}$ and
$\log\{R_1(\tau_\ell)/R_0(\tau_\ell)\}$, respectively.
Absolute values of $Z_{\ell}$ are compared against $c_{\ell}$ for
two-sided tests.}
\label{tab:case-study-setting3}
\begin{tabular}{clccccrrc}
\hline
Analysis & Method & $t_\ell$ & $\tau_\ell$ & $n$ & Events & $|Z_\ell|$ & $c_\ell$ & Decision \\
\hline
1 & AH               & 15 & 10 & 582 & 262 & 1.57 & 2.58 & continue \\
  & RMST             & 15 & 10 & 582 & 262 & 0.78 & 2.58 & continue \\
  & Log-rank (std)   & 15 & -- & 582 & 262 & 1.49 & 2.58 & continue \\
  & Log-rank ($\tau$)& 15 & 10 & 582 & 262 & 1.40 & 2.58 & continue \\
\hline
2 & AH               & 20 & 15 & 582 & 349 & 1.62 & 2.48 & continue \\
  & RMST             & 20 & 15 & 582 & 349 & 1.46 & 2.38 & continue \\
  & Log-rank (std)   & 20 & -- & 582 & 349 & 2.15 & 2.42 & continue \\
  & Log-rank ($\tau$)& 20 & 15 & 582 & 349 & 1.79 & 2.43 & continue \\
\hline
3 & AH               & 25 & 20 & 582 & 418 & 2.94 & 2.05 & \textbf{reject} \\
  & RMST             & 25 & 20 & 582 & 418 & 2.08 & 1.98 & \textbf{reject} \\
  & Log-rank (std)   & 25 & -- & 582 & 418 & 2.76 & 2.00 & \textbf{reject} \\
  & Log-rank ($\tau$)& 25 & 20 & 582 & 418 & 2.78 & 2.01 & \textbf{reject} \\
\hline
\end{tabular}
\end{table}

\section{Discussion}
\label{sec:remarks}

We proposed a group sequential testing framework for comparing two treatment groups using the AH. The main theoretical contributions of this paper are twofold: (i) establishing the joint asymptotic distribution of the AH-based sequential test statistics across multiple calendar-time analyses, with a general covariance structure that accommodates analysis-specific truncation times $\tau_\ell$; and (ii) deriving the independent-increments property under a fixed truncation time, which permits the use of standard software to calculate rejection boundaries. When the truncation times $\tau_\ell$ vary across analyses, rejection boundaries corresponding to a given error-spending function can be calculated by a Monte Carlo method.

A constraint shared with RMST-based group sequential tests is that a meaningful analysis at time $t=t_\ell$ requires sufficient follow-up beyond the truncation time $\tau_\ell$. If a common truncation time $\tau$ is used across all interim and final analyses, interim analyses can only be performed once adequate follow-up to $\tau$ has accrued. Consequently, interim analyses may occur close to the planned end of the trial, reducing the practical benefit of early stopping. Allowing $\tau_\ell$ to increase across analyses alleviates this limitation, but is less appealing for RMST-based methods because RMST estimands, such as the RMST difference, depend strongly on the choice of $\tau_\ell$. As a result, analyses conducted at different interim analyses may target substantially different parameters, complicating the interpretation of results across analyses. In contrast, the AH-based estimand is generally less sensitive to the truncation time. Since $\eta_g(\tau)$ is an incidence rate, it may remain approximately constant over a range of truncation times. In such settings, sequential tests using varying $\tau_\ell$ effectively assess the same treatment contrast. Moreover, when the study is stopped early or at the final analysis, inversion of the sequential testing procedure can be used to construct a valid confidence interval for this common treatment contrast.

Two additional design considerations are worth noting. First, when the risk set at $\tau_\ell$ becomes small, the normal approximation of test statistic may become problematic. We therefore recommend monitoring the number of patients remaining at risk at $\tau_\ell$ before the $\ell$th analysis and postponing the analysis until a prespecified minimum risk-set size, such as 20 patients, is achieved. In our numerical studies, small risk sets did not lead to noticeable inflation of the type~I error rate. Nevertheless, in practice, imposing a minimum risk-set requirement may provide a useful criterion for determining the timing of interim analyses and help ensure the validity of the asymptotic approximation.

Second, our implementation uses calendar-time-driven monitoring rather than information-based monitoring. Information-based monitoring, in which analyses are performed when the accumulated information reaches prespecified fractions of the total information, can also be accommodated. For the AH-based test statistic, however, the information depends on both the censoring and survival probabilities up to the truncation time at the final analysis. Consequently, the timing of interim analyses cannot be determined solely by the number of observed events and  requires ongoing monitoring of the accumulated information throughout the trial. 
The \texttt{survAHtools} \textsf{R} package \citep{horiguchi2026survahtools} provides tools for estimating the accumulated information and identifying analysis times corresponding to desired information fractions, based on \citet{Horiguchi2026}.

An important practical consideration is that standard alpha-spending software typically produces rejection boundaries at the design stage, assuming that the maximum information available at the final analysis equals the planned information. In practice, however, there is no guarantee that the realized information will match its design value. A remedy is to recompute the rejection boundary at each analysis using the plug-in covariance estimator $\widehat{\Sigma}_\ell$, rather than relying on predetermined boundaries at the design stage.

Several extensions warrant further investigation. First, methods for sample size re-estimation in AH-based group sequential designs would be of considerable practical interest. Second, when the truncation time $\tau_\ell$ varies across analyses, it remains unclear how best to construct confidence intervals for the treatment effect following study termination, either due to early stopping at an interim analysis or upon reaching the final analysis. Developing valid post-stopping inference procedures in this setting is an important topic for future research.

\subsection*{Financial disclosure}
Research reported in this publication was supported by the National Institute of General Medical Sciences of the National Institutes of Health under award number R01GM152499 (HU, LT), and the National Heart Lung and Blood Institute of the National Institutes of Health under award number R01HL089778 (LT). The content is solely the responsibility of the authors and does not necessarily represent the official views of the National Institutes of Health.

\subsection*{Conflict of Interest}
The authors declare no potential conflict of interest.

\subsection*{Data Availability}
The data that support findings in this paper are available from the corresponding author upon reasonable request.

\clearpage

\setcounter{section}{0}
\setcounter{equation}{0}
\setcounter{figure}{0}
\setcounter{table}{0}
\renewcommand{\thesection}{Appendix~\Alph{section}}
\renewcommand{\thesubsection}{\Alph{section}.\arabic{subsection}}
\renewcommand{\figurename}{Appendix Figure}
\renewcommand{\tablename}{Appendix Table}
\numberwithin{equation}{section}
\renewcommand{\theequation}{\Alph{section}.\arabic{equation}}
\renewcommand{\theHsection}{App\Alph{section}}
\renewcommand{\theHequation}{App\Alph{section}.\arabic{equation}}
\renewcommand{\theHfigure}{App\arabic{figure}}
\renewcommand{\theHtable}{App\arabic{table}}

\begin{center}
{\Large\bfseries Appendix\par}
\end{center}
\vskip 1em

This appendix contains derivations referenced from
Sections~2.3--2.5 of the main text (Appendices~A--C),
 additional simulation displays
referenced from Section~3 (Appendix~D), and the companion fixed-$\tau$ illustration referenced from
Section~4 (Appendix~E).
\section{General covariance under varying $\tau$}
\label{app:varying-tau}

This appendix gives the formal weak-convergence statement and the
asymptotic linear representation underlying the covariance kernel
$\mathcal{Q}_g(t_1,t_2,\tau_1,\tau_2)$ used in Section~2.3 of the
main text, the analogous derivation for the difference-scale kernel
$\mathcal{U}_g$, and the integral-identity step that produces the
four-term form.

\subsection{Regularity conditions and joint weak-convergence statement}
\label{ssec:weak-conv}

For $g\in\{0,1\}$ we assume:
\begin{description}
\item[(C1)] The number of analyses $L$ is fixed in advance, with
  $0 < \tau_\ell \le \tau_{\max} < \infty$ for $\ell = 1,\ldots,L$.
\item[(C2)] $F_g(\tau_\ell), R_g(\tau_\ell) > 0$ for all $\ell$ for the log-RAH statistic, and $R_g(\tau_\ell) > 0$ for all $\ell$ for the difference-scale statistic.
\item[(C3)] $\inf_{u\in[0,\tau_{\max}]} H_g(t_1, u)\,S_g(u) > 0$, so
  the expected at-risk denominator does not vanish on the support
  needed by any analysis (the binding case is the earliest analysis,
  since $H_g(t,u)$ is non-decreasing in $t$).
\item[(C4)] Within each arm, $(E_i, T_i, V_i)$ are independent and
  identically distributed; $E_i\perp\!\!\!\perp (T_i, V_i)$; and
  $T_i\perp\!\!\!\perp V_i$.
\item[(C5)] $n_g/n \to \pi_g \in (0,1)$ as $n\to\infty$,  and all
  analysis times $t_\ell$ occur after accrual completion, so that
  $n_g(t_\ell) = n_g$ and $n_g(t_\ell)/n(t_\ell) = n_g/n$ for all
  $\ell$.
\end{description}

Under (C1)--(C5), the joint vector
$\sqrt{n}\,\{\log\hat\theta_R(t_\ell,\tau_\ell) - \log\theta_R(\tau_\ell)\}_{\ell=1}^L$
converges in distribution to a zero-mean Gaussian random vector with
covariance matrix $\Sigma_R$ whose $(\ell,m)$ entry, for $\ell\le m$,
is
\begin{equation}
\Sigma_R(\ell,m)
   = \sum_{g=0}^{1} \pi_g^{-1}
   \{n_g(t_\ell)/n_g(t_m)\}^{1/2}
   \mathcal{Q}_g(t_\ell,t_m,\tau_\ell,\tau_m),
\end{equation}
with $\mathcal{Q}_g$ given by the four-term display in Eqn.(4) in Section~2.3
of the main text. The proof rests on (i) the asymptotic linear
representation of $\log\hat\eta_g(t,\tau)-\log\eta_g(\tau)$ in terms
of the centered Nelson--Aalen process $\hat\Lambda_g - \Lambda_g$
(\S\ref{ssec:linrep}),
(ii) the standard weak-convergence result for the calendar-time
Nelson--Aalen process under (C1)--(C5) due to
\citet{Murray:1999uc}, and (iii) the continuous mapping theorem
applied to the vector of linear functionals of that process, which
yields a multivariate Gaussian limit.

\subsection{Asymptotic linear representation of
$\log\hat\eta_g(t,\tau)$}
\label{ssec:linrep}

Let $\hat\Lambda_g(t,x)$ denote the Nelson--Aalen estimator of
$\Lambda_g(\cdot)$ based on the data available at calendar time $t$.
By the functional delta method applied to the maps
$\Lambda \mapsto S = \exp(-\Lambda)$ and $\Lambda \mapsto R(\tau) =
\int_0^\tau \exp(-\Lambda(u))\,du$, and to their compositions in
$\log\hat\eta_g = \log\hat F_g - \log\hat R_g$, the Hadamard
derivatives at $\Lambda_g$ give the asymptotic linear
representations
\begin{align}
\hat S_g(t,x) - S_g(x) &= -S_g(x)\{\hat\Lambda_g(t,x) - \Lambda_g(x)\} + o_p(n^{-1/2}), \nonumber \\
\hat F_g(t,x) - F_g(x) &=  S_g(x)\{\hat\Lambda_g(t,x) - \Lambda_g(x)\} + o_p(n^{-1/2}), \nonumber \\
\log\hat F_g(t,x) - \log F_g(x) &=
    \frac{S_g(x)}{F_g(x)}\,\{\hat\Lambda_g(t,x) - \Lambda_g(x)\} + o_p(n^{-1/2}), \nonumber \\
\hat R_g(t,\tau) - R_g(\tau) &= -\int_0^{\tau} S_g(u)\,\{\hat\Lambda_g(t,u)-\Lambda_g(u)\}\,du + o_p(n^{-1/2}), \nonumber \\
\log\hat R_g(t,\tau) - \log R_g(\tau) &= -\frac{1}{R_g(\tau)}
    \int_0^{\tau} S_g(u)\,\{\hat\Lambda_g(t,u)-\Lambda_g(u)\}\,du + o_p(n^{-1/2}).
\label{eq:linrep-block}
\end{align}
Combining the third and fifth lines of \eqref{eq:linrep-block} gives
the asymptotic linear representation of $\log\hat\eta_g(t,\tau)$:
\begin{equation}
\log\hat\eta_g(t,\tau) - \log\eta_g(\tau)
\approx
\frac{S_g(\tau)}{F_g(\tau)}\{\hat\Lambda_g(t,\tau) - \Lambda_g(\tau)\}
+ \frac{1}{R_g(\tau)}\int_0^{\tau} S_g(u)
   \{\hat\Lambda_g(t,u)-\Lambda_g(u)\}\,du
   + o_p(n^{-1/2}).
\label{eq:logeta-IF}
\end{equation}

\subsection{Large-sample covariance of the Nelson--Aalen process}

With calendar time $t$ and patient time $x$, define the calendar-time
Nelson--Aalen residual
$Z_n^{(g)}(t,x)=\sqrt{n_g(t)}\,\{\hat\Lambda_g(t,x)-\Lambda_g(x)\}$.
Under (C1)--(C5), \citet[Sect.~3]{Murray:1999uc} show that
$Z_n^{(g)}$ converges weakly to a tight zero-mean Gaussian process
on $\{(t,x): t\in[t_1,t_L],\ x\in[0,\tau_{\max}]\}$ with covariance
\begin{equation}
\operatorname{Cov}\{Z_n^{(g)}(t_1,x_1), Z_n^{(g)}(t_2,x_2)\}
= \int_0^{x_1\wedge x_2} \frac{d\Lambda_g(u)}{H_g(t_2,u)\,S_g(u)},
\qquad  t_1\le t_2,
\label{eq:NAcov}
\end{equation}
where $H_g(t,u)$ is the probability that an arm-$g$ subject enrolled
by calendar time $t$ is still at risk at patient time $u$, and the $S_g(u)$ factor reflects the survival contribution to the at-risk process. 

Substituting \eqref{eq:NAcov}
into \eqref{eq:logeta-IF} for two
calendar/truncation pairs $(t_1,\tau_1)$ and $(t_2,\tau_2)$ produces
four cross-terms; applying the integral identity
\begin{equation}
\int_0^{\tau_1}\!\int_0^{\tau_2}\!\! S(x)S(y)
\Big\{\!\int_0^{x\wedge y}\!\!\! h(u)\,du\Big\}dx\,dy
= \int_0^{\tau_1 \wedge \tau_2}\!\!
   \{R(\tau_1)-R(u)\}\{R(\tau_2)-R(u)\}\,h(u)\,du
\end{equation}
to each cross-term yields the four-term expression for
$\mathcal{Q}_g(t_1,t_2,\tau_1,\tau_2)$ stated in Section~2.3. The
joint asymptotic distribution claimed in \S\ref{ssec:weak-conv}
follows from the independence of the two arms and the continuous
mapping theorem applied to the linear functional in
\eqref{eq:logeta-IF}.

\subsection{DAH covariance kernel $\mathcal{U}_g$}
\label{ssec:DAH-kernel}

The same delta-method calculation applied to
$\hat\eta_g(t,\tau)-\eta_g(\tau)$ on the original (rather than log)
scale gives the asymptotic linear representation
\[
\hat\eta_g(t,\tau) - \eta_g(\tau)
=
\frac{S_g(\tau)}{R_g(\tau)}\{\hat\Lambda_g(t,\tau) - \Lambda_g(\tau)\}
+ \frac{F_g(\tau)}{R_g(\tau)^{2}}
\int_0^{\tau} S_g(u)\{\hat\Lambda_g(t,u) - \Lambda_g(u)\}\,du+o_p(n^{-1/2}).
\]
Combining this expansion with the Nelson--Aalen process covariance
above and the same integral interchange used for $\mathcal{Q}_g$
yields, for $t_1 \le t_2$,
\begin{align*}
\mathcal{U}_g(t_1,t_2,\tau_1,\tau_2) =
& \frac{S_g(\tau_1)}{R_g(\tau_1)}\frac{S_g(\tau_2)}{R_g(\tau_2)}
\int_0^{\tau_1\wedge \tau_2}\frac{d\Lambda_g(u)}{H_g(t_2,u)\,S_g(u)} \\
& + \frac{F_g(\tau_1)}{R_g(\tau_1)^2}\frac{F_g(\tau_2)}{R_g(\tau_2)^2}
\int_0^{\tau_1\wedge \tau_2}
\{R_g(\tau_1)-R_g(u)\}\{R_g(\tau_2)-R_g(u)\}
\frac{d\Lambda_g(u)}{H_g(t_2,u)\,S_g(u)} \\
& + \frac{S_g(\tau_1)}{R_g(\tau_1)}\frac{F_g(\tau_2)}{R_g(\tau_2)^2}
\int_0^{\tau_1\wedge \tau_2}\{R_g(\tau_2)-R_g(u)\}
\frac{d\Lambda_g(u)}{H_g(t_2,u)\,S_g(u)} \\
& + \frac{F_g(\tau_1)}{R_g(\tau_1)^2}\frac{S_g(\tau_2)}{R_g(\tau_2)}
\int_0^{\tau_1\wedge\tau_2}\{R_g(\tau_1)-R_g(u)\}
\frac{d\Lambda_g(u)}{H_g(t_2,u)\,S_g(u)},
\end{align*}
which is structurally identical to $\mathcal{Q}_g$ with
$S_g(\tau)/F_g(\tau)$ replaced by $S_g(\tau)/R_g(\tau)$ and
$1/R_g(\tau)$ replaced by $F_g(\tau)/R_g(\tau)^2$. Summing over arms
gives the cross-covariance form for $\mathcal{T}_D$, for
$t_1 \le t_2$,
\[
\operatorname{Cov}\{\mathcal{T}_D(t_1,\tau_1), \mathcal{T}_D(t_2,\tau_2)\}
= \sum_{g=0}^{1} \{n_g(t_1)/n_g(t_2)\}^{1/2}
   \mathcal{U}_g(t_1,t_2,\tau_1,\tau_2)\,\pi_g^{-1},
\]
which constructs the input variance-covariance matrix used for the Monte Carlo procedure in Section~2.5 when the test statistic of interest is $\mathcal{T}_D$.

\section{Independent-increments property under fixed $\tau$}
\label{app:indep-increments}

Under fixed $\tau$ across analyses, the test-statistic
sequence $\{\mathcal{T}_R(t_\ell,\tau)\}_{\ell=1}^L$ admits an
independent-increments rescaling in the sense of
\citet{Murray:1999uc}, so the standardized vector $(Z_1,\ldots,Z_L)^\top$
has the canonical information-time correlation
$\operatorname{Corr}(Z_\ell, Z_m) = \sqrt{I(t_\ell)/I(t_m)}$
with $I(t) = n(t)/\operatorname{Var}\{\mathcal{T}_R(t,\tau)\}$
the cumulative information at $t$. This is the standard structure
underlying group sequential boundary computation using recursive integrations.

Specializing the four-term kernel $\mathcal{Q}_g(t_1,t_2,\tau_1,\tau_2)$
of Section~2.3 of the main text to $\tau_1=\tau_2=\tau$ gives
\begin{align*}
&\mathcal{Q}_g(t_1,t_2,\tau,\tau) \\
&= \int_0^{\tau}
\left[\left(\frac{S_g(\tau)}{F_g(\tau)}\right)^2
   + \left(\frac{R_g(\tau)-R_g(u)}{R_g(\tau)}\right)^2
   + 2\left(\frac{S_g(\tau)}{F_g(\tau)}\cdot
            \frac{R_g(\tau)-R_g(u)}{R_g(\tau)}\right)\right]
\frac{d\Lambda_g(u)}{H_g(t_2,u)\,S_g(u)} \\
&= \int_0^{\tau}\left(\frac{1}{F_g(\tau)} - \frac{R_g(u)}{R_g(\tau)}\right)^{2}
\frac{d\Lambda_g(u)}{H_g(t_2,u)\,S_g(u)}
= \operatorname{Var}\{\mathcal{R}_g(t_2,\tau)\}.
\end{align*}

Combining the kernel reduction with the general covariance identity
$\operatorname{Cov}\{\mathcal{R}_g(t_1,\tau_1),\mathcal{R}_g(t_2,\tau_2)\}
 = \{n_g(t_1)/n_g(t_2)\}^{1/2}\,\mathcal{Q}_g$
of Section~2.3 yields, for $t_1 \le t_2$,
\[
\operatorname{Cov}\{\mathcal{R}_g(t_1,\tau),\mathcal{R}_g(t_2,\tau)\}
= \{n_g(t_1)/n_g(t_2)\}^{1/2}
  \operatorname{Var}\{\mathcal{R}_g(t_2,\tau)\}.
\]
Summing over the two arms,
\begin{equation}
\operatorname{Cov}\{\mathcal{T}_R(t_1,\tau),\mathcal{T}_R(t_2,\tau)\}
= \{n(t_1)/n(t_2)\}^{1/2}
  \operatorname{Var}\{\mathcal{T}_R(t_2,\tau)\}.
\label{eq:formA}
\end{equation}
Identity~\eqref{eq:formA}
matches the cross-covariance form derived by \citet{Murray:1999uc}
for a common $\tau$; the
calendar-time scaling $\sqrt{n_g(t)}$ used here is identical to
their $\{n^{*}(t)\}^{1/2}$.

Following \citet[Sect.~3]{Murray:1999uc}, define the rescaled process
\begin{equation}
\mathcal{V}_R(t,\tau)
:= \sqrt{n(t)}\,
   [\sigma_R^{2}(t,\tau)]^{-1}\,
   \mathcal{T}_R(t,\tau),
\qquad
\sigma_R^{2}(t,\tau) := \operatorname{Var}\{\mathcal{T}_R(t,\tau)\}.
\label{eq:Udef}
\end{equation}
Direct computation gives
$$\operatorname{Var}\{\mathcal{V}_R(t,\tau)\}
   = n(t)/\sigma_R^{2}(t,\tau) =: I(t),$$
the cumulative information at $t$. Combining \eqref{eq:Udef} with
\eqref{eq:formA}, for $t_1 \le t_2$,
\begin{align*}
\operatorname{Cov}\{\mathcal{V}_R(t_1,\tau), \mathcal{V}_R(t_2,\tau)\}
&= \frac{\sqrt{n(t_1)\,n(t_2)}}{\sigma_R^{2}(t_1, \tau)\,\sigma_R^{2}(t_2, \tau)}
   \cdot \sqrt{n(t_1)/n(t_2)}\,\sigma_R^{2}(t_2, \tau) \\
&= \frac{n(t_1)}{\sigma_R^{2}(t_1, \tau)}
 = I(t_1)
 = \operatorname{Var}\{\mathcal{V}_R(t_1,\tau)\},
\end{align*}
the canonical independent-increments form (cf.\ \citealt{Murray:1999uc},
Sect.~3, eq.~3.3). Equivalently, the standardized statistic
$Z_\ell = \mathcal{V}_R(t_\ell,\tau)/\sqrt{I(t_\ell)}
        = \mathcal{T}_R(t_\ell,\tau)/\sigma_R(t_\ell,\tau)$
satisfies
\[
\operatorname{Corr}(Z_\ell, Z_m)
   = \operatorname{Cov}\{\mathcal{V}_R(t_\ell,\tau), \mathcal{V}_R(t_m,\tau)\}
     /\sqrt{I(t_\ell)\,I(t_m)}
   = \sqrt{I(t_\ell)/I(t_m)},
\qquad \ell \le m,
\]
the standard information-time correlation that off-the-shelf
alpha-spending packages such as \texttt{gsDesign} and
\texttt{ldbounds} consume to compute boundaries.
The same construction with $\mathcal{T}_R$ replaced by
$\mathcal{T}_D$ yields the analogous independent-increments form
for the difference scale.

\section{Validity of the data-adaptive boundary procedure}
\label{app:plug-in}
Throughout, we use the plug-in estimators
$\widehat{\mathcal{Q}}_g$ and $\widehat{\mathcal{U}}_g$
obtained by substituting the empirical counterparts described in
Section~2.3 of the main text into the population kernels $\mathcal{Q}_g$ and $\mathcal{U}_g.$ At analysis $\ell,$ the rejection boundary computation in
Section~2.5 of the main text uses a plug-in estimate
$\widehat\Sigma_\ell$ of $\Sigma_\ell$, the asymptotic (oracle) covariance 
of $(Z_1,\ldots,Z_\ell)$, formed from the snapshot at $t_\ell$. Past
and diagonal entries use the current snapshot
$\widehat{\mathcal{Q}}_g(t_j,t_k,\tau_j,\tau_k)$. 

Under conditions (C1)--(C5) and assuming these design-stage projections
coincide with their population limits,
$\widehat{\mathcal{Q}}_g$ and $\widehat{\mathcal{U}}_g$ are
$\sqrt{n}$-consistent functionals of the Kaplan--Meier estimator at
$t_\ell$, so $\max_\ell|\widehat\Sigma_\ell - \Sigma_\ell|= O_p(n^{-1/2}).$ The rejection boundary is consecutively determined by 
\begin{align*}
 \hat{c}_1=&\tilde{c}_1(\widehat{\Sigma}_1),\\
 \hat{c}_2=&\tilde{c}_2(\widehat{\Sigma}_2, \hat{c}_1),\\
 \hat{c}_3=&\tilde{c}_3(\widehat{\Sigma}_3, \hat{c}_1, \hat{c}_2),\\
 \cdots\\
 \hat{c}_L=&\tilde{c}_L(\widehat{\Sigma}_L, \hat{c}_1, \hat{c}_2, \cdots, \hat{c}_{L-1}),
\end{align*}
where $\tilde{c}_\ell(\tilde{\Sigma}_\ell, \tilde{c}_1, \cdots, \tilde{c}_{L-1})$ is 
{\red
$$ \mbox{the } \left(1-\frac{\alpha_\ell}{1-\sum_{i<\ell}\alpha_i} \right)\mbox{th quantile of } |Z_\ell| \biggm| \max_{i<\ell} |Z_i/\tilde{c}_i|<1, $$
}
and $(Z_1, \cdots, Z_\ell)'$ follows a multivariate Gaussian with mean zero and variance $\tilde{\Sigma}_\ell.$ First,  it is obvious that 
$$\hat{c}_1=c_1+O_p(n^{-1/2}) ~\mbox{and}~ P_{\Sigma_1}(|Z_1|>\hat{c}_1)=\alpha_1+O_p(n^{-1/2}),$$
where $P_\Sigma$ represents the probability measure with respect to $Z \sim N(0, \Sigma).$  Suppose that 
$$\hat{c}_j=c_j+O_p(n^{-1/2})~\mbox{and}~P_{\Sigma_j}\!\left(|Z_j|\ge \hat{c}_j,\ |Z_i|<\hat{c}_i\ \forall i<j\right)=\alpha_j+O_p(n^{-1/2}), j=1, \cdots, \ell-1.$$ 
Then, 
\begin{align*}
&P_{\Sigma_\ell}\!\left(|Z_\ell|\ge \hat{c}_\ell,\ |Z_i|<\hat{c}_i\ \forall i<\ell\right)\\
=&P_{\Sigma_\ell}\!\left(|Z_\ell|\ge \hat{c}_\ell \mid |Z_i|<\hat{c}_i\ \forall i<\ell\right)P_{\Sigma_\ell}\left(\max_{i< \ell}|Z_i/\hat{c}_i|\le 1 \right)\\
=&P_{\hat{\Sigma}_\ell}\!\left(|Z_\ell|\ge \hat{c}_\ell \mid |Z_i|<\hat{c}_i\ \forall i<\ell\right)P_{\Sigma_\ell}\left(\max_{i< \ell}|Z_i/c_i|\le 1 \right)+O_p(n^{-1/2})\\
=& \frac{\alpha_\ell}{\left(1-\sum_{i<\ell}\alpha_i\right)}\times 
\left(1-\sum_{i<\ell}\alpha_i \right)+O_p(n^{-1/2})\\
=& \alpha_\ell+O_p(n^{-1/2}).
\end{align*}
Furthermore,
\begin{align*}
 & P_{\Sigma_\ell}\!\left(|Z_\ell|\ge \hat{c}_\ell,\ |Z_i|<\hat{c}_i\ \forall i<\ell\right)\\
=& P_{\Sigma_\ell}\!\left(|Z_\ell|\ge  c_\ell,\ |Z_i|< c_i\ \forall i<\ell\right)+O_p(n^{-1/2})\\
=& P_{\Sigma_\ell}\!\left(|Z_\ell|\ge  c_\ell,\ |Z_i|< \hat{c}_i\ \forall i<\ell\right)+O_p(n^{-1/2}),
\end{align*}
implying that $\hat{c}_\ell-c_\ell=O_p(n^{-1/2}).$  By induction, 
$$\hat{c}_\ell=c_\ell+O_p(n^{-1/2})~\mbox{and}~P_{\Sigma_\ell}\!\left(|Z_\ell|\ge \hat{c}_\ell,\ |Z_i|<\hat{c}_i\ \forall i<\ell\right)= \alpha_\ell + O_p(n^{-1/2})$$ 
for any $1\le \ell\le L.$

\newpage
\section{Additional simulation displays}
\label{app:additional-displays}

\begin{figure}[ht]
\centering
\includegraphics[width=0.75\textwidth]{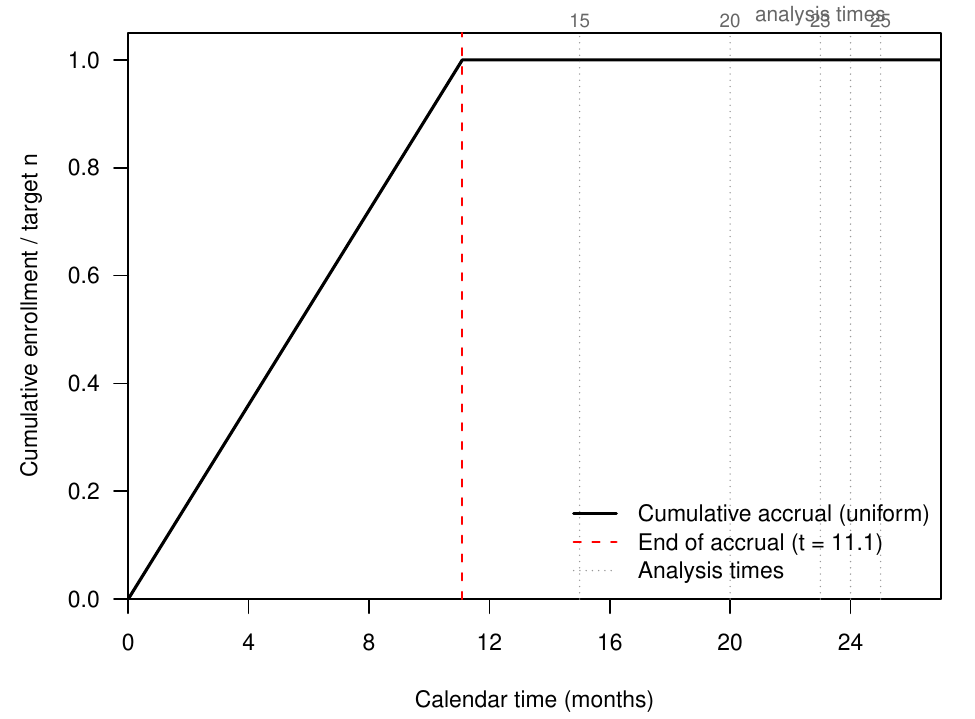}
\caption{Assumed cumulative accrual pattern used in the numerical
studies. Patients are enrolled uniformly over an 11.1-month window;
the $y$-axis is the cumulative enrollment as a fraction of the target
sample size ($n = 582$ or $200$). The red dashed line marks the end
of accrual; gray dotted lines mark the analysis times used in the two
$\tau$-schedule designs.}
\label{fig:accrual}
\end{figure}

This appendix collects two displays referenced from Section~3 of
the main text but moved here for space:
the assumed cumulative accrual pattern (Appendix Figure~\ref{fig:accrual});
and the empirical expected calendar stopping times under the
alternative hypothesis (Appendix Table~\ref{tab:stoptime}).

\begin{table}[ht]
\centering
\caption{Empirical expected calendar stopping time (months) across
alternative settings. Final analysis time is $25$ months for all
settings. Under Scenario~D ($H_0$, $S_1 = S_0$) the expected
stopping times are essentially the final analysis time ($\approx
24.97$ months under the fixed-$\tau$ schedule and $\approx 24.86$
months under the varying-$\tau$ schedule) for all methods, since
rejections occur in only about $5\%$ of replicates; Scenario~D is
therefore omitted from the table.}
\label{tab:stoptime}
\begin{tabular}{lcccc}
\hline
 & $n = 582$, & $n = 582$, & $n = 200$, & $n = 200$, \\
Method & fixed $\tau$ & varying $\tau$ & fixed $\tau$ & varying $\tau$ \\
\hline
\multicolumn{5}{l}{\textit{Scenario A: delayed separation}} \\
AH                           & 23.64 & 22.44 & 24.52 & 24.23 \\
RMST                         & 24.23 & 24.14 & 24.76 & 24.67 \\
Log-rank (standard)          & 23.72 & 22.31 & 24.59 & 24.21 \\
Log-rank ($\tau$-truncated)  & 23.76 & 22.86 & 24.60 & 24.37 \\
\hline
\multicolumn{5}{l}{\textit{Scenario B: proportional hazards}} \\
AH                           & 23.74 & 20.49 & 24.57 & 23.65 \\
RMST                         & 23.71 & 20.69 & 24.57 & 23.68 \\
Log-rank (standard)          & 23.65 & 19.97 & 24.55 & 23.48 \\
Log-rank ($\tau$-truncated)  & 23.66 & 20.30 & 24.56 & 23.59 \\
\hline
\multicolumn{5}{l}{\textit{Scenario C: crossing hazards}} \\
AH                           & 24.41 & 18.68 & 24.80 & 23.02 \\
RMST                         & 23.56 & 15.97 & 24.50 & 21.08 \\
Log-rank (standard)          & 24.14 & 17.71 & 24.73 & 22.53 \\
Log-rank ($\tau$-truncated)  & 24.10 & 17.12 & 24.72 & 22.18 \\
\hline
\end{tabular}
\end{table}

\newpage
\section{Companion fixed-$\tau$ illustration}
\label{app:setting1}

The Section~4 worked example uses varying truncation times
$\tau_\ell$, with boundaries obtained from the plug-in
$\widehat\Sigma$ Monte Carlo. To complement that illustration, this
appendix presents a fixed-$\tau$ version with $n = 582$, $L = 3$
analyses at $t = 23, 24, 25$ months, and $\tau = 20$ months at each
analysis. 

As in Section~4, the analyses are scheduled at pre-specified
calendar times and the alpha-spending increments are pre-specified
rather than computed from a realized information measure; here we
adopt the same increments $(0.01, 0.01, 0.03)$ summing to
$\alpha = 0.05$ as the Section~4 example.
Under fixed $\tau$, the independent-increments structure derived in
Appendix~B makes an alternative route available: one could
define the information time as the reciprocal of the variance of
the AH-based test statistic and obtain the boundaries via
off-the-shelf alpha-spending packages. We do not take that route
here; instead, we apply the Section~2.5 Monte Carlo procedure to
the plug-in covariance, since the same procedure also covers the
varying-$\tau$ setting of Section~4. The dataset selection rule for this illustration matches the Section~4 example.

\begin{table}[ht]
\centering
\caption{Fixed-$\tau$ example: per-analysis test
statistics, rejection boundaries under the pre-specified spending
increments, and decisions. The AH and RMST tests use
the log-ratio statistic $\log\{\eta_1(\tau)/\eta_0(\tau)\}$ and
$\log\{R_1(\tau)/R_0(\tau)\}$, respectively.
Absolute values of $Z_\ell$ are compared against $c_\ell$ for two-sided tests.}
\label{tab:case-study-setting1}
\begin{tabular}{clcccrrl}
\hline
Analysis & Method & $t_\ell$ & $n$ & Events & $|Z_\ell|$ & $c_\ell$ & Decision \\
\hline
1 & AH               & 23 & 582 & 389 & 2.19 & 2.58 & continue \\
  & RMST             & 23 & 582 & 389 & 2.09 & 2.58 & continue \\
  & Log-rank (std)   & 23 & 582 & 389 & 2.35 & 2.58 & continue \\
  & Log-rank ($\tau$)& 23 & 582 & 389 & 2.40 & 2.58 & continue \\
\hline
2 & AH               & 24 & 582 & 401 & 2.25 & 2.33 & continue \\
  & RMST             & 24 & 582 & 401 & 2.14 & 2.33 & continue \\
  & Log-rank (std)   & 24 & 582 & 401 & 2.39 & 2.33 & \textbf{reject} \\
  & Log-rank ($\tau$)& 24 & 582 & 401 & 2.46 & 2.33 & \textbf{reject} \\
\hline
3 & AH               & 25 & 582 & 413 & 2.20 & 1.96 & \textbf{reject} \\
  & RMST             & 25 & 582 & 413 & 2.07 & 1.96 & \textbf{reject} \\
  & Log-rank (std)   & 25 & 582 & 413 & 2.20 & 1.96 & \textbf{reject} \\
  & Log-rank ($\tau$)& 25 & 582 & 413 & 2.35 & 1.96 & \textbf{reject} \\
\hline
\end{tabular}
\end{table}

\begin{figure}[ht]
\centering
\includegraphics[width=0.75\textwidth]{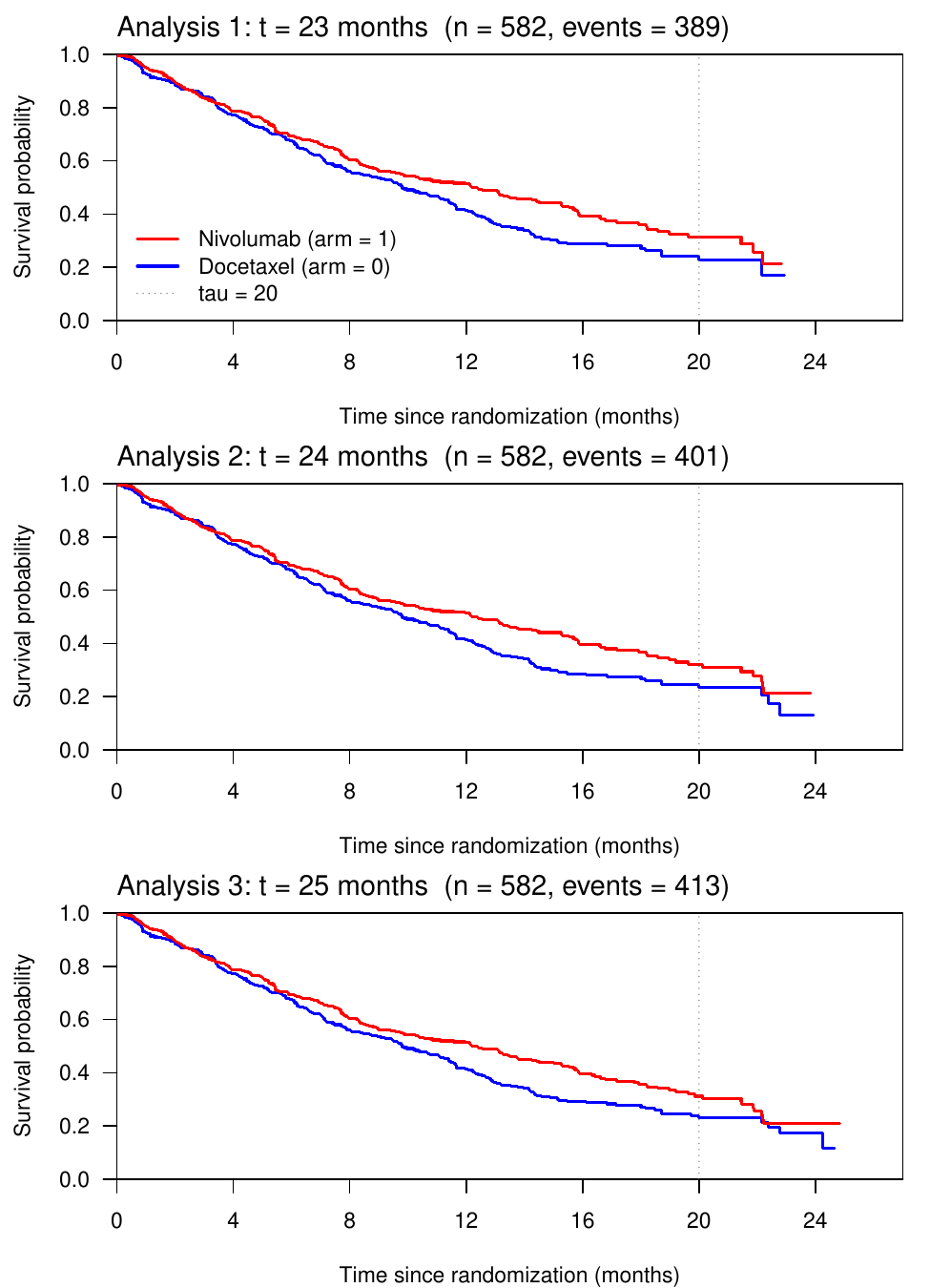}
\caption{Companion example: Kaplan--Meier estimates at
each of the three sequential analyses for the selected replicate
(nivolumab, red; docetaxel, blue; vertical dotted line at $\tau=20$).
The three snapshots differ only in follow-up duration and number of
observed events.}
\label{fig:case-study-km}
\end{figure}

At the first analysis ($c_1\approx 2.58$) none of the four
procedures rejects. At the second analysis ($c_2\approx 2.33$) the
two log-rank variants cross the boundary; AH and RMST continue. At
the third analysis ($c_3\approx 1.96$) AH and RMST also reject. All
four procedures reach the same conclusion in this replicate; the
log-rank variants stop earliest.
Because the three analyses sit
post-accrual within a narrow two-month window, the per-analysis
covariance matrices barely differ across the four methods, so the
$c_\ell$ are essentially common to two decimals.

\end{document}